# Optimal Joint State and Unknown Input Estimation for Linear Systems

**Enno Breukelman**[*] **Henrik Sandberg**[*]

[*] *KTH Royal Institute of Technology, School of Electrical Engineering and Computer Science, Department of Decision and Control Systems, Malvinas väg 10, SE-100 44 Stockholm, Sweden (email: cebre@kth.se, hsan@kth.se)*

**Abstract:** In this paper, we address the problem of estimating internal states and unknown inputs to a stochastic discrete-time linear time-invariant (LTI) system. We consider an LTI system with potentially correlated, but zero-mean and white, process and measurement noise. By allowing for a delayed estimation of states and inputs from a stacked vector of multiple measured outputs, we cover a large class of LTI systems. First, we establish a necessary and sufficient condition under which a delayed estimation is unbiased. Then, we propose an algorithm that jointly and with minimum variance estimates the internal states and the unknown input. Finally, we prove convergence of the proposed algorithm.

*Keywords:* Estimation and filtering, Linear systems

## 1. INTRODUCTION

Unknown inputs, such as faults, disturbances, or adversarial signals, are ubiquitous in practical control systems. In contrast to zero-mean noise, these inputs may be unconstrained, necessitating special treatment to maintain the control system's performance. While prior knowledge, such as boundedness or known dynamics, can aid robust estimation, we consider the general case where such assumptions are relaxed.

In continuous-time systems, the asymptotic reconstruction of unknown inputs and the corresponding necessary and sufficient conditions have been widely studied. Results on strong detectability and invertibility have been shown for example using geometric tools Bejarano et al. (2009) or linear algebraic equations over rings Loreto & Eberard (2023). Sundaram (2012) and Gillijns (2007) provide overviews of analogue properties for detectability and inversions in discrete-time systems.

A key line of work in stochastic discrete-time systems begins with the minimum-variance unbiased estimator proposed in Gillijns & De Moor (2007), which jointly estimates the internal states and unknown inputs. Similar works include Yong et al. (2016) and Abooshahab et al. (2022). A key aspect of this group of algorithms is that the state estimate is computed for the same time step as measurements are available, while the input estimate is delayed by one time step.

In this paper, we utilize tools from delayed left-inversion, which directly employ a potentially longer delay in the estimation. This approach yields more relaxed conditions on the LTI system, compared to real-time estimation algorithms. Our approach builds on the optimal state estimator for stochastic systems described in Sundaram & Hadjicostis (2006). It relies on a single system transformation for a potentially multistep delay, rather than multiple transformations for each added step in the delay, as performed in Yong et al. (2015). We extend the existing optimal state estimation algorithm by the following aspects:

1. Simultaneously with the delayed state estimation, we provide an unknown input estimate.
2. We treat potential correlation between process and measurement noise.
3. We investigate the unbiasedness of the estimator when the initial state or input is unknown.
4. We provide a convergence analysis of the proposed estimator, proving unbiasedness and minimum-variance estimation.

*Relation to the conference version:* The present version adds the convergence analysis of Section 2.3, relaxes the Gaussian noise assumption, states Proposition 3 and its proof more precisely, and corrects minor errors; the estimator itself is unchanged. The noise cross-covariance in the numerical example was revised, as the original value did not yield a valid joint covariance, and the stated process noise covariance was corrected to the value used in the simulations.

[*] This work was supported in part by the Wallenberg AI, Autonomous Systems and Software Program (WASP) funded by the Knut and Alice Wallenberg Foundation, and by the Swedish Research Council (grant 2023-04770).

# 2. MAIN RESULT

Consider an LTI system in the form of

$$\begin{aligned} x[k+1] &= Ax[k] + Bu[k] + w[k], \\ y[k] &= Cx[k] + Du[k] + v[k], \end{aligned} \tag{1}$$

where $x \in \mathbb{R}^n$, $u \in \mathbb{R}^m$, $y \in \mathbb{R}^p$ and state-space matrices of appropriate dimension. The noise is zero-mean and white, where $\Sigma_v \in \mathbb{R}^{p \times p}$, such that $\Sigma_v \succ 0$. Note, however, that the noise is correlated with

$$\mathbb{E}\left[\begin{bmatrix} w[k] \\ v[k] \end{bmatrix} \begin{bmatrix} w[j]^\top & v[j]^\top \end{bmatrix}\right] =: \begin{bmatrix} \Sigma_w & \Sigma_{wv} \\ \Sigma_{wv}^\top & \Sigma_v \end{bmatrix} \delta_{kj}, \tag{2}$$

where $\delta_{kj}$ is the Kronecker delta and $\Sigma_w \in \mathbb{R}^{n \times n}$, $\Sigma_{wv} \in \mathbb{R}^{n \times p}$ such that $\Pi_w := \Sigma_w - \Sigma_{wv}\Sigma_v^{-1}\Sigma_{wv}^\top \succeq 0$. Additionally, we assume a general case where $\text{rank}\left[B^\top \, D^\top\right]^\top = m' \leq m$. Our problem statement reads as follows.

*Problem Statement*
Using $y[k]$, all model parameters $(A, B, C, D)$ and the noise characteristics $\Sigma_v, \Sigma_w, \Sigma_{wv}$, estimate $x[k]$ by $\hat{x}[k]$ and $u[k]$ by $\hat{u}[k]$ possibly with a delay, but without bias:

$$\lim_{k \to \infty} \mathbb{E}[\hat{x}[k] - x[k]] = 0, \quad \lim_{k \to \infty} \mathbb{E}[\hat{u}[k] - u[k]] = 0,$$

for any initialization. Further, estimate the state and the unknown input with minimal estimation error covariance:

$$\begin{aligned} &\min\left[\text{tr}\left(\mathbb{E}\left[(\hat{x}[k] - x[k])(\hat{x}[k] - x[k])^\top\right]\right)\right], \\ &\min\left[\text{tr}\left(\mathbb{E}\left[(\hat{u}[k] - u[k])(\hat{u}[k] - u[k])^\top\right]\right)\right]. \end{aligned}$$

We first consider the noise-free case and then relate it to the unbiased estimate of the noisy case.

## *2.1 Obtaining an unbiased estimate*

First, let $w[k] \equiv 0, v[k] \equiv 0$, such that we investigate

$$\begin{aligned} x[k+1] &= Ax[k] + Bu[k], \\ y[k] &= Cx[k] + Du[k]. \end{aligned} \tag{3}$$

Let $\left[B'^\top \, D'^\top\right]^\top$ denote $m'$ linearly independent columns in $\left[B^\top \, D^\top\right]^\top$, such that

$$\text{rank}\begin{bmatrix} B \\ D \end{bmatrix} = \text{rank}\begin{bmatrix} B' \\ D' \end{bmatrix} = m'. \tag{4}$$

Further, let $L \in \mathbb{N}$ and the matrices $M \in \mathbb{R}^{n \times n}$ and $K \in \mathbb{R}^{n \times p(L+1)}$ be such that

$$\hat{x}[k+1] = M\hat{x}[k] + Ky[k:k+L] \tag{5}$$

is a linear state estimator, delayed by $L$ time steps. We denote stacked vectors, e.g. of the outputs, as

$$y[k:k+L] := \left[y[k]^\top \;\; y[k+1]^\top \;\; \ldots \;\; y[k+L]^\top\right]^\top.$$

This stacked vector of outputs can also be found as

$$y[k:k+L] = \mathcal{O}_L x[k] + \mathcal{I}_L u[k:k+L], \tag{6}$$

where $\mathcal{O}_L$ denotes the *observability matrix* and $\mathcal{I}_L$ the *invertibility matrix* for the unknown input. These matrices are computed recursively using

$$\mathcal{O}_L := \begin{bmatrix} C \\ \mathcal{O}_{L-1}A \end{bmatrix}, \; \mathcal{I}_L := \begin{bmatrix} D & 0 \\ \mathcal{O}_{L-1}B & \mathcal{I}_{L-1} \end{bmatrix},$$

with $\mathcal{O}_0 := C$ and $\mathcal{I}_0 := D$. We are now in place to use the following result on the convergence of (5). It is Sundaram (2012) Thm. 3.4, with linearly dependent inputs removed as in Hautus (1983) Sec. 3.

*Proposition 1.* There exists a delay $L$ and matrices $M, K$ such that the estimator (5) for (3) converges, i.e., $\hat{x}[k] \to x[k]$, for arbitrary $x[0]$, $u[k]$ and $\hat{x}[0] \in \mathbb{R}^n$, if and only if

$$\text{rank}\begin{bmatrix} A - zI & B \\ C & D \end{bmatrix} = n + \text{rank}\begin{bmatrix} B \\ D \end{bmatrix}, \forall z \in \mathbb{C}, |z| \geq 1. \quad (7) \triangle$$

The error $e[k] := \hat{x}[k] - x[k]$ of the estimator satisfies

$$\begin{aligned} e[k+1] = {} & M\hat{x}[k] - (A - K\mathcal{O}_L)x[k] \\ & - Bu[k] + K\mathcal{I}_L u[k:k+L]. \end{aligned}$$

Sundaram (2012) shows that if (7) holds, one can find a delay $L$ and a matrix $K$, for which

$$M = A - K\mathcal{O}_L, \quad K\mathcal{I}_L = [B \;\; 0 \;\; \ldots \;\; 0],$$

such that $e[k+1] = Me[k]$ with $M$ Schur stable.

*Remark 1*: The delay of the estimate $L$ is bounded by $n$, see Sundaram (2012) Thm. 2.4. In practical application, one would use the smallest possible delay $L$, which is the smallest integer $i$ for which $m' = \text{rank}[\mathcal{I}'_i] - \text{rank}[\mathcal{I}'_{i-1}]$, with $\mathcal{I}'_i$ the invertibility matrix of $(A, B', C, D')$. We refer to it as the *inherent delay* of the system.

We extend (5) using $O \in \mathbb{R}^{m \times n}$ and $P \in \mathbb{R}^{m \times p(L+1)}$ to further reconstruct the unknown inputs with

$$\hat{u}[k] = O\hat{x}[k] + Py[k:k+L]. \tag{8}$$

Combining Proposition 1 with the invertibility condition of Sundaram (2012) Thm. 2.7 yields the following result.

*Proposition 2.* There exists a delay $L$ and matrices $M, K, O, P$ such that the estimators (5) and (8) for (3) converge, i.e., $\hat{x}[k] \to x[k]$ and $\hat{u}[k] \to u[k]$, for arbitrary $x[0]$, $u[k]$ and $\hat{x}[0] \in \mathbb{R}^n$, if and only if

$$\text{rank}\begin{bmatrix} A - zI & B \\ C & D \end{bmatrix} = n + m, \;\; \forall z \in \mathbb{C}, |z| \geq 1. \quad (9) \; \triangle$$

The structure of the estimators (5) and (8) is not unique. We now propose to jointly estimate the states and unknown inputs by extending the state-space with an auxiliary state serving as a memory of the input

$$\begin{aligned} \check{x}[k+1] = \begin{bmatrix} x[k+1] \\ x_a[k+1] \end{bmatrix} &= \overbrace{\begin{bmatrix} A & 0 \\ 0 & 0 \end{bmatrix}}^{\check{A}} \begin{bmatrix} x[k] \\ x_a[k] \end{bmatrix} + \overbrace{\begin{bmatrix} B \\ I \end{bmatrix}}^{\check{B}} u[k], \\ y[k] &= \underbrace{[C \;\; 0]}_{\check{C}} \begin{bmatrix} x[k] \\ x_a[k] \end{bmatrix} + Du[k]. \end{aligned} \tag{10}$$

*Lemma 1.* There exists a delay $L$ and matrices $\check{M}, \check{K}$ such that an estimator of the type (5) for $\check{x}[k]$ in (10) converges, i.e., $\hat{\check{x}}[k] \to \check{x}[k]$, for arbitrary $\check{x}[0]$, $u[k]$ and $\hat{\check{x}}[0]$, if and only if (9) holds. $\triangle$

**Proof**. To estimate the states of (10), we invoke Proposition 1, stating that we require

$$\text{rank}\begin{bmatrix} \check{A} - zI & \check{B} \\ \check{C} & D \end{bmatrix} = \check{n} + \text{rank}\begin{bmatrix} \check{B} \\ D \end{bmatrix}, \forall z \in \mathbb{C}, |z| \geq 1.$$

Substituting in matrix definitions and using $\check{n} = n + m$, we obtain for all $|z| \geq 1$ that

$$\text{rank}\begin{bmatrix} A - zI_n & 0 & B \\ 0 & -zI_m & I_m \\ C & 0 & D \end{bmatrix} = n + m + \text{rank}\begin{bmatrix} B \\ I_m \\ D \end{bmatrix}. \tag{11}$$

The rank condition needs to hold for $|z| \geq 1$, where $zI_m$ does not lose its rank. Hence, we can modify (11) by performing column-wise elimination and extracting $m$ from the rank condition, yielding equivalence with (9). $\square$

Thus, the condition on estimating the augmented state $\check{x}[k]$ is equivalent to the condition on jointly estimating $x[k]$ and $u[k]$. In the literature, (7) is often referred to as the property of *strong detectability*; (9) adds invertibility, cf. Sundaram (2012) Thm. 2.7. In fact, (9) is a necessary condition for estimators of any kind, including non-linear estimators, to simultaneously estimate the states and inputs of a system of the form (3).

*Proposition 3.* Consider system (3) and an estimator, linear or nonlinear, producing $\hat{x}[k+1]$ and $\hat{u}[k]$ from $\hat{x}[0]$ and $y[0:k+L]$. It converges, i.e., $\hat{x}[k] \to x[k]$ and $\hat{u}[k] \to u[k]$, for arbitrary $x[0]$, $u[k]$ and $\hat{x}[0]$ only if (9) holds. $\triangle$

**Proof**. We prove the contrapositive. Assume (9) is violated, and denote the estimates as

$$\begin{aligned} \hat{x}[k+1] &= f_k(\hat{x}[0], y[0:k+L]), \\ \hat{u}[k] &= g_k(\hat{x}[0], y[0:k+L]), \end{aligned} \tag{12}$$

with arbitrary, possibly nonlinear or learned, maps $f_k$ and $g_k$. This class includes (5) and (8). The only property used below is that, for the same $\hat{x}[0]$, two trajectories with the same output receive the same estimates.

With zero initial state and zero input, (3) has zero state and output. Therefore, the estimates must satisfy, for every $\hat{x}[0] \in \mathbb{R}^n$,

$$y[k] = 0, \forall k \geq 0 \Rightarrow \hat{u}[k] \to 0, \hat{x}[k] \to 0, \text{ as } k \to \infty. \tag{13}$$

Now let $u[k] = u_0 z^k$ and $x[k] = x_0 z^k$ with $z \in \mathbb{C}$ and $Cx_0 + Du_0 = 0$, i.e., zero output. Since

$$x[1] = x_0 z = Ax_0 + Bu_0, \quad Cx_0 + Du_0 = 0, \tag{14}$$

multiplying these equations by $z^k$ shows that these signals are consistent with (3) if and only if

$$\begin{bmatrix} A - zI & B \\ C & D \end{bmatrix} \begin{bmatrix} x_0 \\ u_0 \end{bmatrix} = \begin{bmatrix} 0 \\ 0 \end{bmatrix}. \tag{15}$$

If (9) is violated, (15) holds for some $z = z_0$ with $|z_0| \geq 1$ and $\left[x_0^\top \, u_0^\top\right]^\top \neq 0$. Then $u[k] = u_0 z_0^k$ results in $x[k] = x_0 z_0^k$ and $y[k] \equiv 0$, and $x[k]$ and $u[k]$ do not both decay to zero. If $z_0 \notin \mathbb{R}$, the real or the imaginary part of this trajectory is a real, non-decaying trajectory of (3) with $y[k] \equiv 0$. By (13), the estimates for it tend to zero, such that $\hat{x}[k] \nrightarrow x[k]$ or $\hat{u}[k] \nrightarrow u[k]$. $\square$

We now turn to the noisy case, i.e., $w[k] \neq 0, v[k] \neq 0$ in (1), and highlight the impact of the noise on the estimation. The stacked vector of outputs of (1) can be written as

$$\begin{aligned} y[k:k+L] = \mathcal{O}_L x[k] &+ \mathcal{I}_L u[k:k+L] \\ &+ \mathcal{I}_L^w w[k:k+L] + v[k:k+L], \end{aligned}$$

where $\mathcal{I}_L^w$ is the invertibility matrix for the process noise

$$\mathcal{I}_L^w = \begin{bmatrix} 0 & 0 \\ \mathcal{O}_{L-1} & \mathcal{I}_{L-1}^w \end{bmatrix}, \quad \mathcal{I}_0^w = 0.$$

Now, we can set up a state estimator using (5), and find the error $e[k] := \hat{x}[k] - x[k]$ of the delayed estimate as

$$\begin{aligned} e[k+1] = {} & (A - K\mathcal{O}_L)e[k] \\ & -Bu[k] + K\mathcal{I}_L u[k:k+L] \\ & -w[k] + K\mathcal{I}_L^w w[k:k+L] + Kv[k:k+L]. \end{aligned} \tag{16}$$

The estimation error of the unknown inputs using $O = -P\mathcal{O}_L$ then reads as

$$\begin{aligned} \hat{u}[k] - u[k] = {} & -P\mathcal{O}_L e[k] + P\mathcal{I}_L u[k:k+L] - u[k] \\ & +P\mathcal{I}_L^w w[k:k+L] + Pv[k:k+L]. \end{aligned} \tag{17}$$

We observe that noise impacts both the state estimation error in (16) and the reconstruction of the unknown input in (17). The dependency of the estimation errors on $w[k:k+L]$ and $v[k:k+L]$, multiple time steps of the noise, is also referred to as the noise being colored with respect to the error, cf. Sundaram & Hadjicostis (2006).

Considering the unbiased nature of the noise $\mathbb{E}[w[k]] = 0$, $\mathbb{E}[v[k]] = 0$ and Proposition 1, we observe that the state estimation error (16) satisfies $\mathbb{E}[e[k]] \to 0$ in the noisy case if and only if $e[k] \to 0$ when $w[k] = 0$, $v[k] = 0$. Using Proposition 2, we further observe that (17) satisfies $\mathbb{E}[\hat{u}[k] - u[k]] \to 0$ in the noisy case if and only if $\hat{u}[k] - u[k] \to 0$ in the noise-free case. Let us summarize this in the following theorem.

*Theorem 1.* In the noisy case, there exist $L, M, K, O, P$ such that the estimator using (5) and (8) is unbiased for arbitrary $x[0]$, $u[k]$ and $\hat{x}[0]$ if and only if (9) holds.

Reconstructing $u[k]$ via (8), however, introduces additional noise dependencies, which must be addressed when minimizing the estimation variance. Note that Theorem 1 only asserts that naively applying an estimator designed for the noise-free case to the noisy case is unbiased. In the following sections, we introduce a new method to compute a gain that–if possible–simultaneously minimizes the error covariance.

### 2.2 Constructing an input-decoupled estimator

We adapt the procedure for an optimal state estimator described in Sundaram & Hadjicostis (2006) to our problem setup, providing an estimate of the unknown input through state augmentation and accounting for correlated process and measurement noise. We refer to optimality in the sense of minimum error covariance among unbiased reduced-order estimators that are linear in the delayed outputs $y[k:k+L]$ and whose error is decoupled from the unknown input.

In the design of our estimator, we perform the following steps, with our modifications in Steps 1, 3, and 7:

1. Decorrelate process and measurement noise.
2. Augment the state vector by process and measurement noise, yielding an estimation error that is not colored with respect to the noise.
3. Add an auxiliary state that acts as a one-step memory of the unknown input $u[k]$.
4. Find the states that can be computed linearly from the outputs $y[k:k+L]$.
5. Transform the state-space to separate those states from the remaining ones.
6. Design a reduced-order estimator for the remaining states, decoupled from the unknown input.
7. Extract the estimate of the state and unknown input from the augmented state variable.

We now successively go through the steps and in a subsequent section provide the convergence analysis.

### *Step 1: Decorrelating the noise*

To decorrelate the noise of the original system, we add $T(y[k] - Cx[k] - Du[k] - v[k]) = 0$ to the state equation, as in Siew Chan et al. (1984) Sec. II, with $T := \Sigma_{wv}\Sigma_v^{-1}$, to obtain

$$x[k+1] = \tilde{A}x[k] + \tilde{B}u[k] + Ty[k] + \tilde{w}[k],$$

where $\tilde{A} := A - TC$, $\tilde{B} := B - TD$ and $\tilde{w}[k] := w[k] - Tv[k]$.

### *Step 2: Augmenting the state by the noise*

Next, we expand the state-space by all but the last time step in the stacked vector of process and measurement noise vectors. Without loss of generality, we assume $L \geq 2$, such that $\tilde{w}[k : k+L-2]$ is nonempty. The transformed system reads as

$$\begin{aligned} \bar{x}[k+1] &= \bar{A}\bar{x}[k] + \bar{B}u[k] + \bar{T}y[k] + \bar{B}_n n[k], \\ y[k] &= \bar{C}\bar{x}[k] + Du[k], \end{aligned}$$

where

$$\bar{x}[k] := \begin{bmatrix} x[k] \\ \tilde{w}[k : k+L-2] \\ v[k : k+L-1] \end{bmatrix}, \quad n[k] := \begin{bmatrix} \tilde{w}[k+L-1] \\ v[k+L] \end{bmatrix}.$$

The detailed matrix definitions are given in Appendix A. The benefit of this reformulation is that the new representation features no noise in the outputs. Additionally, the error of the estimate will not be colored by the new noise vector, which will become apparent later.

### *Step 3: A one-step memory of the input*

We now introduce the auxiliary state $x_a[k]$ that serves as a one-step memory for the unknown input $u[k]$

$$\begin{aligned} \check{x}[k+1] = \begin{bmatrix} \bar{x}[k+1] \\ x_a[k+1] \end{bmatrix} &= \overbrace{\begin{bmatrix} \bar{A} & 0 \\ 0 & 0 \end{bmatrix}}^{\check{A}} \begin{bmatrix} \bar{x}[k] \\ x_a[k] \end{bmatrix} + \overbrace{\begin{bmatrix} \bar{B} \\ I \end{bmatrix}}^{\check{B}} u[k] \\ &\quad + \underbrace{\begin{bmatrix} \bar{T} \\ 0 \end{bmatrix}}_{\check{T}} y[k] + \underbrace{\begin{bmatrix} \bar{B}_n \\ 0 \end{bmatrix}}_{\check{B}_n} n[k], \\ y[k] &= \underbrace{\begin{bmatrix} \bar{C} & 0 \end{bmatrix}}_{\check{C}} \begin{bmatrix} \bar{x}[k] \\ x_a[k] \end{bmatrix} + Du[k]. \end{aligned} \tag{18}$$

We denote the augmented state as $\check{x}[k] := \left[\bar{x}[k]^\top \; x_a[k]^\top\right]^\top$. With the following theorem, we show the connection to the original system (1).

*Theorem 2.* There exists a delayed estimate of the states $\check{x}[k]$ using (5) that is unbiased for arbitrary $\check{x}[0]$, $u[k]$ and $\hat{\check{x}}[0]$ if and only if (9) holds.

**Proof**. The noise $n[k]$ in (18) is a concatenation and linear combination of the zero-mean white noise $w, v$ in (1). Therefore, we can use the same argument we used in Theorem 1 and inspect the noise-free system to infer unbiasedness of the estimate. First, we invoke Lemma 1, yielding that

$$\text{rank}\begin{bmatrix} \check{A} - zI & \check{B} \\ \check{C} & D \end{bmatrix} = \check{n} + \text{rank}\begin{bmatrix} \check{B} \\ D \end{bmatrix}, \quad \forall |z| \geq 1, \tag{19}$$

with $\check{n} = nL + pL + m$ holds at the same time as

$$\text{rank}\begin{bmatrix} \bar{A} - zI & \bar{B} \\ \bar{C} & D \end{bmatrix} = (n+p)L + m, \; \forall |z| \geq 1. \tag{20}$$

Substituting the matrix definitions of $\bar{A}, \bar{B}, \bar{C}$, and performing row- and column-wise elimination, we see that (20) holds if and only if

$$\text{rank}\begin{bmatrix} A - zI_n & 0 & B \\ 0 & -zI_\theta & 0 \\ C & 0 & D \end{bmatrix} = (n+p)L + m,$$

with $\theta = n(L-1) + pL$, for all $|z| \geq 1$. Using a similar argument as in Lemma 1, considering $z$ outside of the unit circle, this holds at the same time as (9). $\square$

### *Step 4: The linear functional of the state*

We return to the estimation algorithm and investigate what states of $\check{x}[k]$ can be directly computed from $y[k : k+L]$. For that, we find the stacked vector of outputs of (18) as

$$\begin{aligned} y[k : k+L] = \; & \check{\mathcal{O}}_L \check{x}[k] + \check{\mathcal{I}}_L u[k : k+L] \\ & + \mathcal{I}_L^y y[k : k+L] + \mathcal{I}_L^n n[k], \end{aligned} \tag{21}$$

with new observability and invertibility matrices, which are provided in Appendix A. Notice, however, that the invertibility matrix for $n[k]$,

$$\mathcal{I}_L^n = \begin{bmatrix} 0 & 0 \\ C & I_p \end{bmatrix}, \tag{22}$$

features $pL$ zero rows, such that $L$ time steps of the output vector $y[k : k+L]$ are independent from $n[k]$.

Let $\bar{\mathcal{P}}$ be a matrix with rows that form a basis for the left nullspace of $\check{\mathcal{I}}_{L-1}$. Let then $\mathcal{P} := \begin{bmatrix} \bar{\mathcal{P}} & 0 \end{bmatrix}$, where there are $p$ zero columns appended. As shown in Sundaram & Hadjicostis (2006), we then have that $\mathcal{P}\check{\mathcal{I}}_L = 0$ and $\mathcal{P}\mathcal{I}_L^n = 0$, and left-multiplying (21) by $\mathcal{P}$ yields

$$\mathcal{P}(I - \mathcal{I}_L^y)y[k : k+L] = \mathcal{P}\check{\mathcal{O}}_L \check{x}[k], \tag{23}$$

with full row-rank of $\text{rank}\left[\mathcal{P}\check{\mathcal{O}}_L\right] = \gamma_L = Lp - \text{rank}\left[\check{\mathcal{I}}_{L-1}\right]$. We now have obtained a rank-$\gamma_L$ linear functional of the augmented state.

### *Step 5: Transforming the state-space*

Next, we perform a transformation allowing us to estimate the remaining states with

$$\mathcal{T} := \begin{bmatrix} \mathcal{P}\check{\mathcal{O}}_L \\ \mathcal{H} \end{bmatrix}, \tag{24}$$

where $\mathcal{H}$ is chosen such that $\mathcal{T}$ is invertible. Further, it is possible to choose $\mathcal{H}$ and $\mathcal{P}$ such that $\mathcal{T}$ is orthogonal, which we assume from here on. We denote the new states as $\delta[k] := \mathcal{T}\check{x}[k] = \left[\delta_1[k]^\top \; \delta_2[k]^\top\right]^\top$, satisfying

$$\begin{aligned} \begin{bmatrix} \delta_1[k+1] \\ \delta_2[k+1] \end{bmatrix} = \; & \overbrace{\begin{bmatrix} A_{11} & A_{12} \\ A_{21} & A_{22} \end{bmatrix}}^{\mathcal{T}\check{A}\mathcal{T}^\top} \begin{bmatrix} \delta_1[k] \\ \delta_2[k] \end{bmatrix} + \begin{bmatrix} \mathcal{P}\check{\mathcal{O}}_L \\ \mathcal{H} \end{bmatrix} \check{B}u[k] \\ & + \begin{bmatrix} \mathcal{P}\check{\mathcal{O}}_L \\ \mathcal{H} \end{bmatrix} \check{B}_n n[k] + \begin{bmatrix} \mathcal{P}\check{\mathcal{O}}_L \\ \mathcal{H} \end{bmatrix} \check{T}y[k]. \end{aligned}$$

From the linear functional, we already have that

$$\delta_1[k] = \mathcal{P}\check{\mathcal{O}}_L \check{x}[k] = \mathcal{P}(I - \mathcal{I}_L^y)y[k : k+L]. \tag{25}$$

The rows of $\mathcal{P}$ cancel $\check{\mathcal{I}}_L$ and $\mathcal{I}_L^n$ at once and leave (23) free of input, noise, and recursion, such that $\delta_1[k]$ is a static function of the measured data, namely the strongly observable subspace.

What is remaining is an estimator for $\delta_2[k]$, satisfying

$$\begin{aligned} \delta_2[k+1] = {} & A_{22}\delta_2[k] + A_{21}\mathcal{P}(I - \mathcal{I}_L^y)y[k:k+L] \\ & + \mathcal{H}\check{B}u[k] + \mathcal{H}\check{B}_n n[k] + \mathcal{H}\check{T}y[k]. \end{aligned} \tag{26}$$

*Step 6: The reduced-order estimator*

We find another algebraic equation for the estimator design, by letting $\mathcal{U}$ be a matrix for which $\begin{bmatrix} \bar{\mathcal{P}}^\top & \mathcal{U}^\top \end{bmatrix}^\top$ is square and invertible. Further, let

$$\mathcal{G} := \begin{bmatrix} \mathcal{U} & 0 \\ 0 & I_p \end{bmatrix}, \quad \mathcal{F} := \begin{bmatrix} \mathcal{P} \\ \mathcal{G} \end{bmatrix}. \tag{27}$$

It then follows that

$$\mathcal{F}\check{\mathcal{I}}_L = \begin{bmatrix} 0 \\ \mathcal{G}\check{\mathcal{I}}_L \end{bmatrix}, \quad \mathcal{F}\mathcal{I}_L^n = \begin{bmatrix} 0 \\ \mathcal{G}\mathcal{I}_L^n \end{bmatrix}, \quad \mathcal{F}\check{\mathcal{O}}_L\mathcal{T}^\top = \begin{bmatrix} I_{\gamma_L} & 0 \\ L_1 & L_2 \end{bmatrix}.$$

We utilize this when left-multiplying (21) with $\mathcal{F}$, where

$$\begin{aligned} \begin{bmatrix} \mathcal{P} \\ \mathcal{G} \end{bmatrix}(I - \mathcal{I}_L^y)y[k:k+L] = {} & \begin{bmatrix} I_{\gamma_L} & 0 \\ L_1 & L_2 \end{bmatrix}\delta[k] \\ & + \begin{bmatrix} 0 \\ \mathcal{G}\check{\mathcal{I}}_L \end{bmatrix}u[k:k+L] + \begin{bmatrix} 0 \\ \mathcal{G}\mathcal{I}_L^n \end{bmatrix}n[k]. \end{aligned} \tag{28}$$

It is apparent that the first $\gamma_L$ rows in (28) do not contribute to $\delta_2[k]$. We can therefore extract

$$\begin{aligned} (\mathcal{G} - L_1\mathcal{P})(I - \mathcal{I}_L^y)y[k:k+L] = {} & L_2\delta_2[k] \\ & + \mathcal{G}\check{\mathcal{I}}_L u[k:k+L] + \mathcal{G}\mathcal{I}_L^n n[k]. \end{aligned} \tag{29}$$

Finally, the estimation $\hat{\delta}_2[k]$ of $\delta_2[k]$ is constructed using (26) and (29) with the filter gain $K_k$, and takes the shape

$$\begin{aligned} \hat{\delta}_2[k+1] = {} & A_{22}\hat{\delta}_2[k] + A_{21}\mathcal{P}(I - \mathcal{I}_L^y)y[k:k+L] \\ & + K_k\Big((\mathcal{G} - L_1\mathcal{P})(I - \mathcal{I}_L^y)y[k:k+L] \\ & - L_2\hat{\delta}_2[k]\Big) + \mathcal{H}\check{T}y[k]. \end{aligned} \tag{30}$$

The error $\varepsilon[k+1] := \hat{\delta}_2[k+1] - \delta_2[k+1]$ reads as

$$\begin{aligned} \varepsilon[k+1] = {} & (A_{22} - K_k L_2)\varepsilon[k] + \Big(K_k\mathcal{G}\mathcal{I}_L^n - \mathcal{H}\check{B}_n\Big)n[k] \\ & + \Big(K_k\mathcal{G}\check{\mathcal{I}}_L - \begin{bmatrix} \mathcal{H}\check{B} & 0 & \ldots & 0 \end{bmatrix}\Big)u[k:k+L], \end{aligned} \tag{31}$$

and it now becomes apparent that it is dependent on $n[k]$ and not $n[k:k+L]$, i.e., we have avoided the coloration. To make the error $\varepsilon[k]$ of the estimator independent from the unknown input, it needs to hold that

$$K_k\mathcal{G}\check{\mathcal{I}}_L = \begin{bmatrix} \mathcal{H}\check{B} & 0 & \ldots & 0 \end{bmatrix}. \tag{32}$$

In Sundaram & Hadjicostis (2006) Thm. 4, it is shown that a matrix $K_k$ fulfilling this requirement exists if and only if $\operatorname{rank}\left[\check{\mathcal{I}}_L\right] - \operatorname{rank}\left[\check{\mathcal{I}}_{L-1}\right] = m$, i.e., the original system is invertible. Indeed, comparing (21) to (6) gives $\check{\mathcal{I}}_L = (I - \mathcal{I}_L^y)\mathcal{I}_L$, with $I - \mathcal{I}_L^y$ invertible, such that the upper bound of the delay for the original system also applies to the reduced-order estimator.

In (31), we can see how the design of $K_k$ affects the impact of $u[k:k+L]$ and $n[k]$ on the error. We now investigate how $K_k$ can be designed to fulfill (32), and postpone the minimization of the impact of $n[k]$ on $\varepsilon[k+1]$ to Section 2.3. For that, let $\mathcal{N}$ be a matrix whose rows form a basis for the left nullspace of the last $Lm$ columns of $\mathcal{G}\check{\mathcal{I}}_L$. More precisely, we can find $\mathcal{N}$ such that it fulfills

$$\mathcal{N}\mathcal{G}\check{\mathcal{I}}_L = \begin{bmatrix} 0 & 0 \\ I_m & 0 \end{bmatrix}. \tag{33}$$

The number of rows in $\mathcal{N}$ can be computed as

$$\dim(\mathcal{N}) = (L+1)p - \gamma_L - \operatorname{rank}\left[\check{\mathcal{I}}_{L-1}\right] = p.$$

Considering (32), we can follow that $K_k$ needs to have the form $K_k = \begin{bmatrix} K_{1,k} & K_{2,k} \end{bmatrix}\mathcal{N}$, where $K_{1,k}$ has $p - m$ columns and $K_{2,k}$ has $m$ columns. Using this, (32) turns into

$$\begin{bmatrix} K_{1,k} & K_{2,k} \end{bmatrix}\begin{bmatrix} 0 & 0 \\ I_m & 0 \end{bmatrix} = \begin{bmatrix} \mathcal{H}\check{B} & 0 & \ldots & 0 \end{bmatrix}, \tag{34}$$

from which we find that $K_{2,k} = \mathcal{H}\check{B}$ and $K_{1,k}$ is free and can be designed to minimize the impact of the noise on the estimate. Notice, however, that $K_{1,k}$ is nonzero only if $p > m$, meaning that there need to be more measured outputs than unknown inputs. Using $\mathcal{N}$, we partition

$$\mathcal{N}L_2 =: \begin{bmatrix} \Phi_1 \\ \Phi_2 \end{bmatrix}, \qquad \mathcal{N}\mathcal{G}\mathcal{I}_L^n =: \begin{bmatrix} \Psi_1 \\ \Psi_2 \end{bmatrix} \tag{35}$$

to rewrite the error as

$$\begin{aligned} \varepsilon[k+1] = {} & \Big(A_{22} - K_{1,k}\Phi_1 - \mathcal{H}\check{B}\Phi_2\Big)\varepsilon[k] \\ & + \Big(K_{1,k}\Psi_1 + \mathcal{H}\check{B}\Psi_2 - \mathcal{H}\check{B}_n\Big)n[k]. \end{aligned}$$

Now, let $\mathcal{A} := \left(A_{22} - \mathcal{H}\check{B}\Phi_2\right)$ and $\mathcal{B} := \mathcal{H}\left(\check{B}\Psi_2 - \check{B}_n\right)$, such that

$$\varepsilon[k+1] = \left(\mathcal{A} - K_{1,k}\Phi_1\right)\varepsilon[k] + \left(\mathcal{B} + K_{1,k}\Psi_1\right)n[k]. \tag{36}$$

After enforcing decoupling from the unknown input, only the $p - m$ rows of $\Phi_1$ remain available for the estimator design, and none if $p = m$. Both cases are treated in Section 2.3.

*Step 7: Recovering the estimates*

Using this reduced-order estimator, the estimate of the augmented state $\check{x}[k]$ can be recovered through

$$\hat{\check{x}}[k] = \mathcal{T}^\top\hat{\delta}[k] = \mathcal{T}^\top\begin{bmatrix} \mathcal{P}(I - \mathcal{I}_L^y)y[k:k+L] \\ \hat{\delta}_2[k] \end{bmatrix},$$

and from that we can extract the first $n$ entries to find $\hat{x}[k]$ and the last $m$ entries to find $\hat{u}[k-1]$.

### 2.3 Minimum-variance gain and convergence

This section is not part of the conference version. The decoupling constraint (32) leaves $p - m$ free columns in $K_{1,k}$, so the convergence analysis splits into two regimes. Both rest on the same detectability property, which we state first.

*Lemma 2.* The pair $(\mathcal{A}, \Phi_1)$ is detectable if and only if (9) holds. $\triangle$

**Proof**. Theorem 4 in Sundaram & Hadjicostis (2005), applied to the augmented system (18), states that

$$\operatorname{rank}\begin{bmatrix} zI - A_{22} + \mathcal{H}\check{B}\Phi_2 \\ \Phi_1 \end{bmatrix} = \dim(\delta_2), \;\; \forall |z| \geq 1,$$

if and only if the rank condition in (19) holds. Since $\mathcal{A} = A_{22} - \mathcal{H}\check{B}\Phi_2$, the left-hand side is equivalently

$$\operatorname{rank} \begin{bmatrix} zI - \mathcal{A} \\ \Phi_1 \end{bmatrix} = \dim(\delta_2), \;\; \forall |z| \geq 1,$$

which is the detectability condition for $(\mathcal{A}, \Phi_1)$. By Theorem 2, (19) is equivalent to (9). $\square$

In the following we assume that $p > m$ and we treat $p = m$ as a special case afterwards. We design $K_{1,k}$ to minimize the error covariance, which turns (36) into a Riccati difference equation, and then show that the resulting gain is stabilizing.

Let $\Sigma_k := \mathbb{E}\big[\varepsilon[k]\varepsilon[k]^\top\big]$ denote the mean-square error matrix of the reduced-order estimate, and let

$$\Pi := \mathbb{E}\big[n[k]n[k]^\top\big] = \begin{bmatrix} \Pi_w & 0 \\ 0 & \Sigma_v \end{bmatrix} \succeq 0 \tag{37}$$

collect the prior knowledge about the process and measurement noise. Propagating (36), and using that $n[k]$ is white while $\varepsilon[k]$ depends only on $n[j]$ with $j < k$, gives

$$\begin{aligned} \Sigma_{k+1} = {} & \big(\mathcal{A} - K_{1,k}\Phi_1\big)\Sigma_k\big(\mathcal{A} - K_{1,k}\Phi_1\big)^\top \\ & + \big(\mathcal{B} + K_{1,k}\Psi_1\big)\Pi\big(\mathcal{B} + K_{1,k}\Psi_1\big)^\top. \end{aligned} \tag{38}$$

Let now

$$Q := \mathcal{B}\Pi\mathcal{B}^\top, \; R := \Psi_1\Pi\Psi_1^\top, \; S := -\mathcal{B}\Pi\Psi_1^\top, \tag{39}$$

where, in general, $S$ need not vanish. Additionally, let

$$M_k := \mathcal{A}\Sigma_k\Phi_1^\top + S, \quad W_k := \Phi_1\Sigma_k\Phi_1^\top + R. \tag{40}$$

The following lemma shows that $W_k$ and $R$ are invertible.

*Lemma 3.* Let $\Theta \in \mathbb{R}^{(p-m)\times p}$ denote the first $p - m$ rows of the last $p$ columns of $\mathcal{N}$ and let $\Sigma_0 \succeq 0$. Then $\Psi_1 = \Theta\big[C \; I_p\big]$,

$$R = \Theta\big(C\Pi_w C^\top + \Sigma_v\big)\Theta^\top \succ 0, \tag{41}$$

and $W_k \succ 0$ for every $k$. $\triangle$

**Proof**. Using (22) and (27) gives $\Psi_1 = \Theta\big[C \; I_p\big]$, and hence

$$R = \Theta\big(C\Pi_w C^\top + \Sigma_v\big)\Theta^\top. \tag{42}$$

Since $C\Pi_w C^\top + \Sigma_v \succ 0$, it remains to show that $\Theta$ has full row rank.

Suppose $\eta^\top\Theta = 0$ and let $\omega := \eta^\top\mathcal{N}_1\mathcal{G}$, where $\mathcal{N}_1 = [\mathcal{N}_{11} \; \Theta]$. By (33), $\omega\check{\mathcal{I}}_L = 0$, while

$$\omega\mathcal{I}_L^n = \eta^\top\Psi_1 = \eta^\top\Theta\big[C \; I_p\big] = 0. \tag{43}$$

From the structure of $\mathcal{I}_L^n$ in (22), the latter implies that the last $p$ entries of $\omega$ are zero. Hence $\omega$ lies in the row space of $\mathcal{P}$. By construction, $\omega$ also lies in the row space of $\mathcal{G}$. Since $\mathcal{F} = \big[\mathcal{P}^\top \; \mathcal{G}^\top\big]^\top$ is invertible, this implies $\omega = 0$. As $\mathcal{N}_1$ and $\mathcal{G}$ have full row rank, we obtain $\eta = 0$. Thus, $\Theta$ has full row rank and therefore $R \succ 0$.

Finally, (38) gives $\Sigma_k \succeq 0$ for all $k$, and hence

$$W_k = \Phi_1\Sigma_k\Phi_1^\top + R \succeq R \succ 0. \tag{44}$$

$\square$

*Remark 2*: A rank deficiency of $\Theta$ would make $R$ singular, i.e., some direction of $\Psi_1 n[k]$ would be noise-free and encode a deterministic algebraic constraint. The proof shows that no such direction survives, as it would have to lie in the left nullspace of $\check{\mathcal{I}}_{L-1}$, which Step 4 has already claimed for $\mathcal{P}$ and which $\mathcal{U}$ complements by construction.

Expanding (38) and completing the square in $K_{1,k}$, using $W_k \succ 0$, yields

$$\begin{aligned} \Sigma_{k+1} = {} & \mathcal{A}\Sigma_k\mathcal{A}^\top + Q - M_k W_k^{-1} M_k^\top \\ & + \big(K_{1,k} - M_k W_k^{-1}\big) W_k \big(K_{1,k} - M_k W_k^{-1}\big)^\top, \end{aligned} \tag{45}$$

which collects the gain in a single quadratic term. This term vanishes if and only if $K_{1,k} = M_k W_k^{-1}$, the unique minimizer, minimal for all $k$ as (38) is nondecreasing in $\Sigma_k$. The observer gain in (30) becomes

$$K_k = \big[K_{1,k} \;\; \mathcal{H}\check{B}\big]\mathcal{N}, \quad K_{1,k} = M_k W_k^{-1}. \tag{46}$$

Inserting (46) into (45) leaves the error covariance satisfying the following Riccati equation

$$\begin{aligned} \Sigma_{k+1} &= \mathcal{A}\Sigma_k\mathcal{A}^\top + Q - M_k W_k^{-1} M_k^\top \\ &= \mathcal{A}\Sigma_k\mathcal{A}^\top + \mathcal{B}\Pi\mathcal{B}^\top \\ &\quad - \big(\mathcal{A}\Sigma_k\Phi_1^\top + S\big)\big(\Phi_1\Sigma_k\Phi_1^\top + R\big)^{-1}\big(\mathcal{A}\Sigma_k\Phi_1^\top + S\big)^\top. \end{aligned} \tag{47}$$

It remains to establish that it is stabilizing, for which we invoke the convergence results of De Souza et al. (1986). These are stated for uncorrelated process and measurement noise. Since in our case a potentially $S \neq 0$ enters (47) through $M_k$, we need to perform the following decorrelation.

Applying Siew Chan et al. (1984) Sec. II to (47), which is well defined by Lemma 3, we let

$$\begin{aligned} \mathcal{A}_s &:= \mathcal{A} - SR^{-1}\Phi_1 = \mathcal{A} + \mathcal{B}\Pi\Psi_1^\top R^{-1}\Phi_1, \\ Q_s &:= Q - SR^{-1}S^\top = \mathcal{B}\big(\Pi - \Pi\Psi_1^\top R^{-1}\Psi_1\Pi\big)\mathcal{B}^\top, \end{aligned} \tag{48}$$

where $Q_s \succeq 0$ is the covariance of the part of the process noise that cannot be inferred linearly from $\Psi_1 n[k]$. Substituting $\mathcal{A} = \mathcal{A}_s + SR^{-1}\Phi_1$ into (47), the recursion becomes

$$\Sigma_{k+1} = \mathcal{A}_s\Sigma_k\mathcal{A}_s^\top + Q_s - \mathcal{A}_s\Sigma_k\Phi_1^\top W_k^{-1}\Phi_1\Sigma_k\mathcal{A}_s^\top. \tag{49}$$

Before we can claim exponential convergence towards a stabilizing solution of the Riccati equation, we need to make the following technical assumption.

**Assumption 1.** The pair $\left(\mathcal{A}_s, Q_s^{1/2}\right)$ has no uncontrollable mode on the unit circle.

We are now in place to state the convergence result.

*Theorem 3.* Let (9) hold, let $\Sigma_0 \succ 0$, and let Assumption 1 hold when $p > m$. Then for every initialization $\hat{\delta}_2[0]$, the estimates of Steps 1–7 are unbiased,

$$\lim_{k\to\infty} \mathbb{E}[\hat{x}[k] - x[k]] = 0, \quad \lim_{k\to\infty} \mathbb{E}[\hat{u}[k] - u[k]] = 0,$$

with both errors decaying exponentially fast in the mean and with an error covariance converging to the minimal one among all gains admissible by (32). Conversely, if (9) fails, no gain admissible by (32) makes the estimates unbiased for every initialization. $\triangle$

**Proof**. Taking expectations in (36) and using $\mathbb{E}[n[k]] = 0$ results in

$$\mathbb{E}[\varepsilon[k+1]] = \big(\mathcal{A} - K_{1,k}\Phi_1\big)\mathbb{E}[\varepsilon[k]], \tag{50}$$

so the remainder of the proof concerns the stability of the reduced-order error dynamics $\big(\mathcal{A} - K_{1,k}\Phi_1\big)$.

*Necessity.* If (9) fails, Lemma 2 provides $v \neq 0$ and $|\lambda| \geq 1$ with $\mathcal{A}v = \lambda v$ and $\Phi_1 v = 0$, so that $\big(\mathcal{A} - K_{1,k}\Phi_1\big)v = \lambda v$ for every $K_{1,k}$, such that (50) does not converge to zero.

*Sufficiency:* $p = m$. Here, $K_{1,k}$, $\Phi_1$, and $\Psi_1$ are empty, such that $K_k = \mathcal{H}\check{B}\mathcal{N}$ is unique and minimality is immediate.

Then, (50) reads as $\mathbb{E}[\varepsilon[k+1]] = \mathcal{A}\mathbb{E}[\varepsilon[k]]$, and (9) gives $\rho(\mathcal{A}) < 1$ by Lemma 2.

*Sufficiency:* $p > m$. By (49), the recursion is the Riccati difference equation of De Souza et al. (1986) for $(\mathcal{A}_s, \Phi_1, Q_s, R)$, with $R \succ 0$ by Lemma 3. We can also assert that

$$Q_s = \mathcal{B}(\Pi - \Pi\Psi_1^\top R^{-1}\Psi_1\Pi)\mathcal{B}^\top \succeq 0. \tag{51}$$

Indeed, letting $Z := \Psi_1\Pi^{1/2}$ gives $R = ZZ^\top \succ 0$ and

$$\Pi - \Pi\Psi_1^\top R^{-1}\Psi_1\Pi = \Pi^{1/2}\left(I - Z^\top (ZZ^\top)^{-1} Z\right)\Pi^{1/2} \succeq 0,$$

since $I - Z^\top (ZZ^\top)^{-1} Z$ is an orthogonal projector and hence positive semidefinite.

Because $\mathcal{A}_s = \mathcal{A} - SR^{-1}\Phi_1$, the two pairs $(\mathcal{A}_s, \Phi_1)$ and $(\mathcal{A}, \Phi_1)$ are detectable together. Thus, Lemma 2 makes (9) equivalent to detectability of $(\mathcal{A}_s, \Phi_1)$. Theorem 4.1 in De Souza et al. (1986) then gives $\Sigma_k \to \Sigma_\infty$ exponentially fast, with $\Sigma_\infty$ being the unique stabilizing solution, for the gain

$$K_{s,k} = \mathcal{A}_s\Sigma_k\Phi_1^\top W_k^{-1}. \tag{52}$$

Using (48) and (40), we find that

$$\begin{aligned}
\mathcal{A}_s - K_{s,k}\Phi_1 &= \mathcal{A} - SR^{-1}\Phi_1 \\
&\quad -(\mathcal{A} - SR^{-1}\Phi_1)\Sigma_k\Phi_1^\top W_k^{-1}\Phi_1 \\
&= \mathcal{A} - (\mathcal{A}\Sigma_k\Phi_1^\top + S)W_k^{-1}\Phi_1 \\
&= \mathcal{A} - K_{1,k}\Phi_1,
\end{aligned} \tag{53}$$

whose common limit is Schur stable. Minimality at every $k$ follows from minimizing (45) at every $k$.

In both cases $\hat{\delta}_1[k] = \delta_1[k]$ by (25) and $\mathcal{T}$ is orthogonal, so Step 7 gives $\hat{\check{x}}[k] - \check{x}[k] = \mathcal{H}^\top\varepsilon[k]$, whose first $n$ and last $m$ entries are the errors of $\hat{x}[k]$ and $\hat{u}[k-1]$. □

*Remark 3*: If Assumption 1 fails, the filter is not destabilized, as the strong solution always places the closed loop in the closed unit disc. What is lost is that the estimator never forgets its initialization and is unbiased only for $\mathbb{E}[\varepsilon[0]] = 0$.

## 3. NUMERICAL EXAMPLE

As our numerical example, we use and modify Example 2 from Sundaram & Hadjicostis (2006), where

$$A = \begin{bmatrix} 0.1 & 0 & 0 & 0 \\ 0 & 0.2 & 0 & 0 \\ 0 & 0 & 0.3 & 0 \\ 0 & 0 & 0 & 0.9 \end{bmatrix}, B = \begin{bmatrix} 1 & 0 \\ 0 & 1 \\ 1 & 0 \\ 0 & 1 \end{bmatrix}, C = \begin{bmatrix} 1 & 0 & 0 & 0 \\ -1 & 1 & 1 & -1 \\ 0 & 0 & 1 & 0 \end{bmatrix},$$

$$D = 0, \Sigma_{wv} = 0.02 \begin{bmatrix} 5 & 0 & 5 & 0 \\ 0 & 10 & 0 & 5 \\ 5 & 0 & 5 & 4 \end{bmatrix}^\top, \Sigma_w = 0.5I_4, \Sigma_v = 0.3I_3.$$

To demonstrate the effect of reducing the error covariance by using more measured outputs than unknown inputs, we compare the estimation of this system featuring three outputs to the system without the third output.

In both cases, the system has an inherent delay of $L = 2$, so an estimator with a single-step delay would be biased. Equivalently, Assumption 1 in Gillijns & De Moor (2007) is violated. The algorithm in Yong et al. (2015) covers this delay, but assumes uncorrelated noise, and can be extended to longer delays through multiple transformations per added step. In contrast, ours directly uses the inherent delay whenever the system is strongly detectable and invertible, i.e., whenever the rank condition in (9) holds.

Tab. 1. Averaged Mean Square Error (MSE) over 1000 runs of the numerical example.

| | $u_1$ | $u_2$ | $x_1$ | $x_2$ | $x_3$ | $x_4$ |
|---|---|---|---|---|---|---|
| **3 outputs** | 0.37 | 5.07 | 0.32 | 3.96 | 0.32 | 3.41 |
| **2 outputs** | 0.79 | 7.11 | 0.38 | 5.72 | 1.49 | 4.74 |

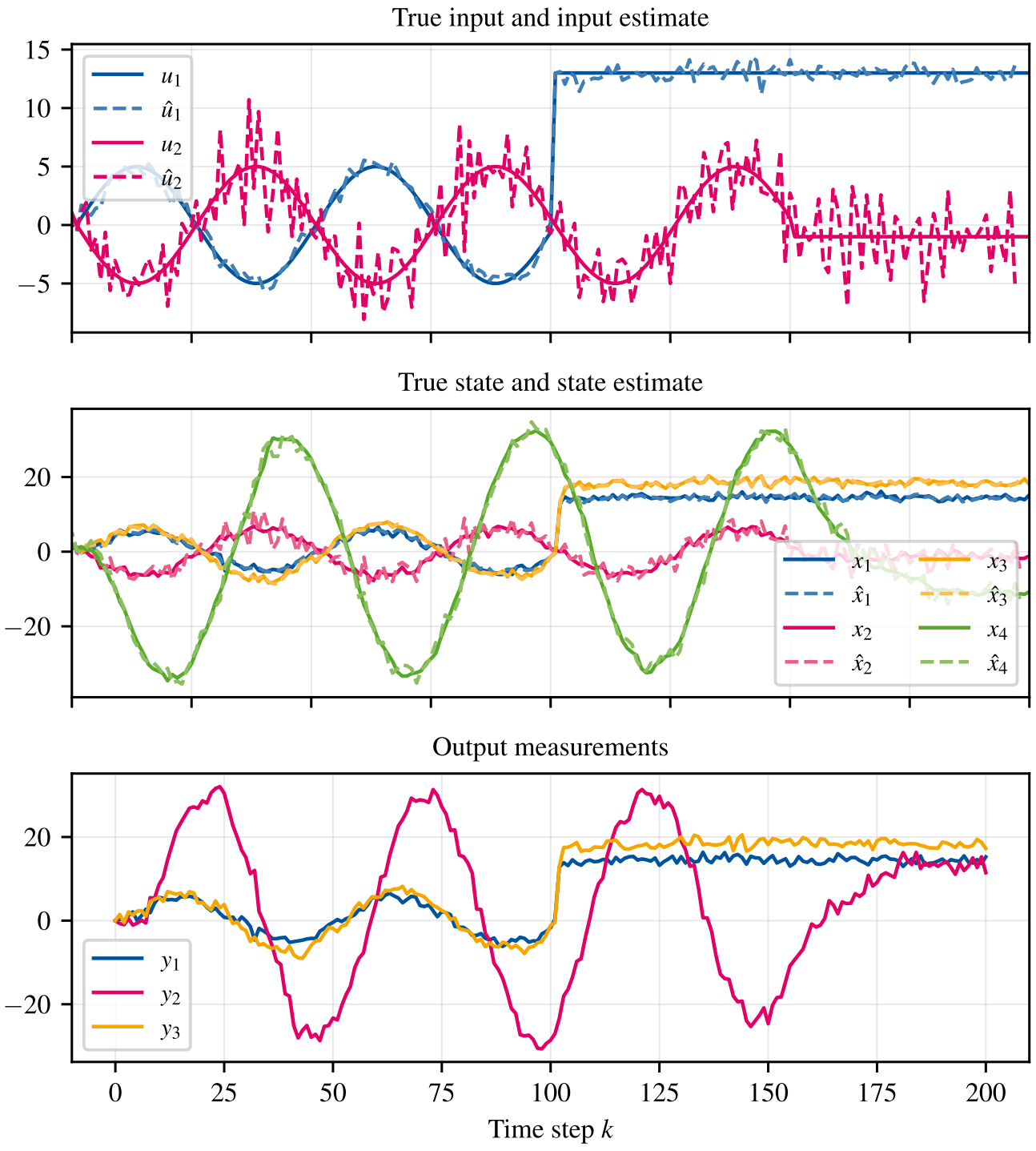

Fig. 1. Input and state estimates are noisy, but unbiased. The estimates are based purely on the outputs in the bottom plot. The delay has been removed to align estimates and real values.

Fig. 1 shows that the input and state estimates (upper two plots) based on the three outputs (lower plot) are unbiased. Tab. 1 compares the mean square errors of the two variants, where one hides the third output from the estimator: the additional degree of freedom effectively reduces the impact of the noise on the estimation. The two-output variant has no free gain $K_{1,k}$ at all, such that, apart from the decorrelation in Step 1, the noise characteristics do not enter its design.

Regarding numerical implementations, the inherent delay and all matrices can be precomputed; only (30), together with (47) and (46), are updated online. The reduced-order estimator has dimension $\dim(\hat{\delta}_2) = m + (n+p)L - \gamma_L$, scaling linearly in $n$ and $L$.

## 4. CONCLUSION

In this paper, we presented an optimal algorithm for jointly estimating states and unknown inputs in stochas-tic linear discrete-time systems, achieving minimal error covariance while handling correlated noise. The estimator relies on an auxiliary state that stores the unknown input with a delay. A key feature of the proposed algorithm is that it exploits the system's inherent delay, which is a property that exists if and only if the system is invertible, rather than imposing a fixed delay length. We showed that strong detectability together with invertibility is a necessary condition for convergence of any such estimator, and that additional measured outputs beyond the number of unknown inputs can be exploited to further reduce the error covariance. Lastly, we provided a convergence analysis of the estimator. Under mild assumptions on the noise, we can prove exponential convergence towards an optimal and unbiased regime. The approach was validated through a numerical example.

## DECLARATION OF GENERATIVE AI

During the preparation of this work, the authors used Claude (Anthropic) in order to reason about derivations, improve the syntax and grammar of the manuscript, and support code generation for the numerical example. After using this tool, the authors reviewed and edited the content as needed and take full responsibility for the content of the published article.

## Appendix A. MATRIX DEFINITIONS

$$
\bar{A} := \left[\begin{array}{cccc|cccc}
\tilde{A} & I_n & \dots & 0 & 0 & 0 & \dots & 0 \\
\vdots & \vdots & \ddots & \vdots & \vdots & \vdots & \ddots & \vdots \\
0 & 0 & \dots & I_n & 0 & 0 & \dots & 0 \\
0 & 0 & \dots & 0 & 0 & 0 & \dots & 0 \\
\hline
0 & 0 & \dots & 0 & 0 & I_p & \dots & 0 \\
\vdots & \vdots & \ddots & \vdots & \vdots & \vdots & \ddots & \vdots \\
0 & 0 & \dots & 0 & 0 & 0 & \dots & I_p \\
0 & 0 & \dots & 0 & 0 & 0 & \dots & 0
\end{array}\right]
$$

$$
\bar{B} := \left[\begin{array}{cccc|ccc} \tilde{B}^\top & 0 & \dots & 0 & 0 & \dots & 0 \end{array}\right]^\top
$$

$$
\bar{T} := \left[\begin{array}{cccc|ccc} T^\top & 0 & \dots & 0 & 0 & \dots & 0 \end{array}\right]^\top
$$

$$
\bar{B}_n := \left[\begin{array}{cccc|cccc}
0 & \dots & 0 & I_n & 0 & \dots & 0 & 0 \\
0 & \dots & 0 & 0 & 0 & \dots & 0 & I_p
\end{array}\right]^\top
$$

$$
\bar{C} := \left[\begin{array}{cccc|cccc} C & 0 & \dots & 0 & I_p & 0 & \dots & 0 \end{array}\right]
$$

$$
\check{\mathcal{O}}_L := \left[\begin{array}{cccc|ccccc}
C & 0 & \dots & 0 & I_p & 0 & \dots & 0 & 0 \\
C\tilde{A} & C & \dots & 0 & 0 & I_p & \dots & 0 & 0 \\
\vdots & \vdots & \ddots & \vdots & \vdots & \vdots & \ddots & \vdots & \vdots \\
C\tilde{A}^{L-1} & C\tilde{A}^{L-2} & \dots & C & 0 & 0 & \dots & I_p & 0 \\
C\tilde{A}^{L} & C\tilde{A}^{L-1} & \dots & C\tilde{A} & 0 & 0 & \dots & 0 & 0
\end{array}\right]
$$

$$
\check{\mathcal{I}}_L := \begin{bmatrix}
D & 0 & \dots & 0 \\
C\tilde{B} & D & \dots & 0 \\
\vdots & \vdots & \ddots & \vdots \\
C\tilde{A}^{L-1}\tilde{B} & C\tilde{A}^{L-2}\tilde{B} & \dots & D
\end{bmatrix}
$$

$$
\mathcal{I}_L^y := \begin{bmatrix}
0 & 0 & 0 & \dots & 0 \\
CT & 0 & 0 & \dots & 0 \\
C\tilde{A}T & CT & 0 & \dots & 0 \\
\vdots & \vdots & \ddots & & \vdots \\
C\tilde{A}^{L-1}T & C\tilde{A}^{L-2}T & \dots & CT & 0
\end{bmatrix}
$$